\documentclass[letterpaper,twocolumn,10pt]{article}
\usepackage{preprint}
\usepackage{graphicx}
\usepackage{grffile}
\usepackage{longtable}
\usepackage{wrapfig}
\usepackage{rotating}

\usepackage{amsmath}
\usepackage{textcomp}

\usepackage{amssymb}
\usepackage{capt-of}
\usepackage{tikz}
\usetikzlibrary{arrows.meta,positioning}
\usepackage{mathtools}
\usepackage{array}
\usepackage{subcaption}
\usepackage{paralist}
\usepackage{algorithm}
\usepackage[noend]{algpseudocode}
\usepackage{pgfplots}
\pgfplotsset{compat=1.18}
\usepackage[title]{appendix}
\usepackage{xspace}
\usepackage[english]{babel}
\usepackage{epstopdf}
\usepackage{makecell}
\usepackage{authblk}
\usepackage{booktabs}
\usepackage{colortbl}

\newcolumntype{C}[1]{>{\centering\arraybackslash}m{#1}}
\newcolumntype{R}[1]{>{\raggedleft\arraybackslash}m{#1}}
\newcolumntype{L}[1]{>{\raggedright\arraybackslash}m{#1}}
\usepackage{multirow}

\newcommand{\squishlist}{
  \begin{list}{$\bullet$}{
    \setlength{\itemsep}{0pt}       \setlength{\parsep}{2pt}
    \setlength{\topsep}{2pt}        \setlength{\partopsep}{0pt}
    \setlength{\leftmargin}{1em}    \setlength{\labelwidth}{1em}
    \setlength{\labelsep}{0.5em} } }

\newcommand{\squishend}{
  \end{list} }

\usepackage[small,compact]{titlesec}
\titlespacing*{\section}{0pt}{6pt plus 2pt minus 1pt}{3pt plus 1pt}
\titlespacing*{\subsection}{0pt}{4.5pt plus 1pt minus 1pt}{2pt plus 1pt}
\usepackage{pifont}

\usepackage{stmaryrd}

\newcommand{\advice}[2]{%
  \vspace{0.08\baselineskip}\noindent
  {\setlength{\fboxsep}{2.5pt}\colorbox{gray!10}{\parbox{\dimexpr\linewidth-2\fboxsep}{%
    \small\textbf{Advice \##1:} #2}}}%
  \vspace{0.08\baselineskip}}

\begin{document}

\date{}

\title{Characterizing and Optimizing LLM Serving on Chiplet GPUs}

\makeatletter
\renewcommand\AB@affilsepx{\hspace{2mm} \protect\Affilfont}
\makeatother

\author[1]{Chihan Cui}
\author[2]{Yang Zhou}
\author[1]{Ming Liu}
\affil[1]{University of Wisconsin--Madison}
\affil[2]{University of California, Davis}

\providecommand{\code}[1]{\texttt{#1}}
\providecommand{\pp}{\,pp\xspace}
\providecommand{\us}{\,\textmu{}s\xspace}
\providecommand{\ev}{\textbf{E}}
\providecommand{\hyp}{\textbf{H}}
\providecommand{\para}[1]{\vspace{0.3\baselineskip}\noindent\textbf{#1}\xspace}

\maketitle
\begin{abstract}
\label{sec:abst}

The transition from monolithic to chiplet-based GPUs challenges conventional LLM serving optimizations. Modern serving systems overlook physically distributed compute, memory, and I/O resources, causing performance anomalies during concurrent computation and communication. Diagnosing these anomalies is challenging because interference spans chiplet boundaries and depends on transfer direction, concurrency, synchronization, and placement. Existing solutions lack visibility into cross-chiplet interactions, overlook physical resource boundaries, or fail to isolate shared resources.

In this paper, we conduct a systematic characterization of chiplet GPUs under concurrent computation and communication, identifying four architectural root causes: cross-die synchronization, shared I/O contention, physical link asymmetry, and insufficient die-level isolation. Based on these findings, we propose three design guidelines for chiplet-aware LLM serving: selecting resource-efficient transports according to physical datapaths, coordinating execution through hardware-aware queue placement and synchronization management, and respecting physical resource boundaries through topology-aware placement and die-level partitioning. We build a chiplet-aware serving system atop vLLM and evaluate disaggregated prefill--decode serving across four LLMs ranging from 30B to 671B parameters on an eight-GPU MI300X server. Our prototype achieves up to 5.08$\times$ the throughput and 16.3$\times$ lower tail latency of colocated serving, while eliminating observed runtime crashes under tensor-parallel serving.

\end{abstract}

\section{Introduction}
\label{sec:intro}

\begin{figure}[!t]
    \centering
    \includegraphics[width=1.0\linewidth]{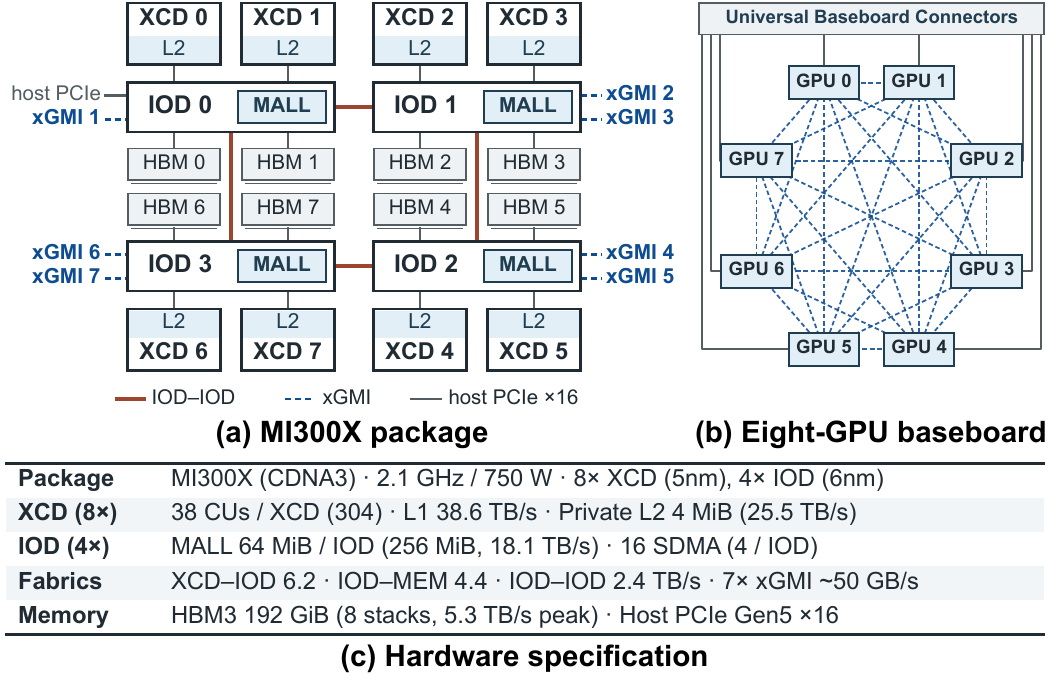}
    \vspace{-0.5\baselineskip}
    \caption{MI300X chiplet layout, eight-GPU baseboard topology, and bandwidth hierarchy~\cite{smith202411}.}
    \vspace{-0.25\baselineskip}
    \label{fig:io-chiplet}
\end{figure}

Chiplet architectures increasingly underpin AI accelerators, enabling resource scaling beyond the reticle limit of monolithic dies~\cite{li2020chiplet,liu2025survey,loh2023next}. GPUs, such as AMD MI300X/MI350X and NVIDIA Blackwell, integrate multiple dies within a package through high-bandwidth interconnects~\cite{sharma2022universal,li2024high,das2024high,brown2025exploring}, exposing them as a single logical accelerator. Meanwhile, the growing computational and memory demands of large language models (LLMs) necessitate distributed serving across GPUs~\cite{kwon2023vllm,zheng2024sglang}. Serving systems employ tensor parallelism, expert parallelism, and prefill--decode disaggregation to distribute computation and memory resources~\cite{deepseek2024v3,zhong2024distserve,patel2024splitwise,qin2025mooncake}, relying on compute--communication overlap to hide data movement latency and maximize hardware utilization~\cite{zhu2025nanoflow,chang2025flux,agrawal2024conccl,pati2025dmalatte}.

However, existing serving systems largely treat each GPU as a monolithic device, assuming unified execution resources, uniform communication paths, and effective compute--communication isolation. These assumptions break on chiplet GPUs, where independent compute-die schedulers operate behind device-wide synchronization semantics, computation and communication traverse shared I/O datapaths, external links attach unevenly to I/O dies, and logical compute partitioning fails to isolate die-local caches. As shown in \S\ref{subsec:moti-gap}, on AMD MI300X, pulling data over a single 50\,GB/s xGMI link, equivalent to only 1\% of aggregate HBM bandwidth, slows concurrent paged attention by up to 15.5$\times$ as transfer concurrency crosses a narrow threshold of 16--24 thread blocks. In contrast, pushing data across four peers at 198\,GB/s incurs only 7\% attention slowdown. Such nonlinear performance cliffs reveal that communication interference depends not merely on resource consumption but also on how software exercises the underlying chiplet architecture.

Understanding and addressing these performance anomalies is challenging because the logical GPU abstraction conceals physical resource organization, while computation and communication interact across distributed schedulers, memory hierarchies, and I/O datapaths. Interference can propagate across chiplet boundaries and varies with transfer direction, concurrency, synchronization, and physical placement. Existing chiplet studies~\cite{ryu2026understanding,pratheek2022designing,wang2024grit,park2025leveraging} primarily examine interconnect performance and memory locality, leaving these cross-resource interactions poorly understood. Serving optimizations based on pipelining and compute partitioning~\cite{zhu2025nanoflow,chang2025flux,deepseek2024v3} operate on logical resources without accounting for physical chiplet boundaries. Even DMA offloading~\cite{agrawal2024conccl,pati2025dmalatte}, which avoids compute-unit contention, remains susceptible to shared I/O contention and synchronization interference. Addressing these challenges requires establishing how software communication decisions interact with physical chiplet resources and translating these insights into serving-system design.

In this paper, we conduct a systematic characterization of chiplet GPUs under concurrent computation and communication (\S\ref{sec:char}). Using AMD MI300X as a representative platform, we combine carefully controlled experiments, hardware performance counters, and fine-grained execution tracing to identify four architectural root causes. First, device-wide synchronization couples independent compute-die schedulers, amplifying local scheduling delays into up to 7$\times$ longer synchronization stalls. Second, shared I/O datapaths expose local memory accesses to remote read-response contention, reducing local HBM bandwidth by up to 93.6\% despite saturated external link throughput remaining unchanged. Third, asymmetric physical link attachment and arbitration cause substantially different interference across logically equivalent GPU-to-GPU connections, with local HBM bandwidth degradation rising from 7.4--8.6\% to 29.0--34.4\% under comparable communication throughput. Fourth, symmetric compute-unit partitioning fails to isolate per-die shared resources (principally private L2 caches), causing over 10$\times$ GEMM slowdown despite disjoint compute allocations. These findings reveal that effective compute--communication overlap requires explicitly managing physical resource dependencies beyond the logical GPU abstraction.

Based on these implications, we propose three design guidelines for chiplet-aware LLM serving (\S\ref{sec:design}). First, select resource-efficient transports according to physical datapaths rather than communication semantics alone. We decouple transfer initiation from buffer ownership, favoring Push-based transfers and DMA offloading to reduce shared I/O and compute-side interference. Second, coordinate execution across physical scheduling domains rather than logical streams. We develop hardware-probed queue placement, concurrency regulation, and request-boundary event coalescing to mitigate scheduling conflicts and synchronization stalls. Third, respect physical resource boundaries when allocating computation and communication resources. We exploit physical link asymmetry through topology-aware communication placement and leverage die-level partitioning to isolate private caches. These guidelines inform serving-system optimizations without requiring hardware modifications.

We build a chiplet-aware serving system atop vLLM and evaluate end-to-end disaggregated prefill--decode serving on an eight-GPU MI300X server across four LLMs ranging from 30B to 671B parameters (\S\ref{sec:eval}). On Qwen3-30B, our optimizations achieve up to 2.11$\times$ higher throughput than unmodified disaggregated serving and 5.08$\times$ higher throughput than colocated serving, while reducing p95 time per output token (TPOT) by up to 16.3$\times$ relative to colocated serving. On larger models, our optimizations maintain comparable throughput while reducing p95 TPOT by 27.1--54.2\% and eliminating observed runtime crashes under tensor-parallel serving. We further quantify the benefits of our proposed transport selection, execution coordination, and physical resource placement, showing their effectiveness across model architectures, context lengths, and parallelism configurations.

\section{Background and Motivation}
\label{sec:moti}

\subsection{Chiplet-based GPU Architectures}
\label{subsec:moti-chiplet}

Chiplet architectures have emerged as an approach to scaling AI accelerators beyond the reticle limit of monolithic dies~\cite{li2020chiplet, liu2025survey, loh2023next}. By partitioning compute, memory, and I/O across smaller dies connected by high-bandwidth on-package interconnects~\cite{sharma2022universal, li2024high, das2024high, das2026introduction, feng2023heterogeneous}, chiplet architectures improve manufacturing yield~\cite{das2024advanced, imec-chiplet, rapidus-chiplet}, accommodate heterogeneous process technologies~\cite{bosch-chiplet, se-chiplet, cadence-chiplet}, and enable modular resource scaling~\cite{peng2023chiplet, chen2024survey, fotouhi2019enabling, mounce2016chiplet}. This trend is evident in accelerators, including AMD MI300X, MI350X, MI455X, NVIDIA Blackwell, Intel Gaudi~3, and Tenstorrent Wormhole~\cite{brown2025exploring}.

We use AMD Instinct MI300X as a representative chiplet GPU. As Figure~\ref{fig:io-chiplet}-a illustrates, each GPU integrates eight Accelerator Complex Dies (XCDs), four interconnected I/O Dies (IODs), and eight HBM3 stacks. Each XCD contains 38 compute units (CUs), independent hardware command schedulers (MECs), and a private 4 MiB L2 cache. Each IOD connects two XCDs and two HBM stacks, houses a 64 MiB slice of the shared last-level cache (MALL) and four SDMA engines, and terminates external I/O links. These chiplets provide 304 CUs, 256 MiB of last-level cache, 192 GiB of HBM, and 16 SDMA engines. In an eight-GPU server, each GPU connects to seven peers through a full-mesh xGMI fabric (Figure~\ref{fig:io-chiplet}-b), with links distributed across four IODs as \{1,2,2,2\}. IOD 0 connects to the host through a PCIe Gen5 $\times$16 link.

\begin{figure*}[!t]
    \centering
    \includegraphics[width=1.0\linewidth]{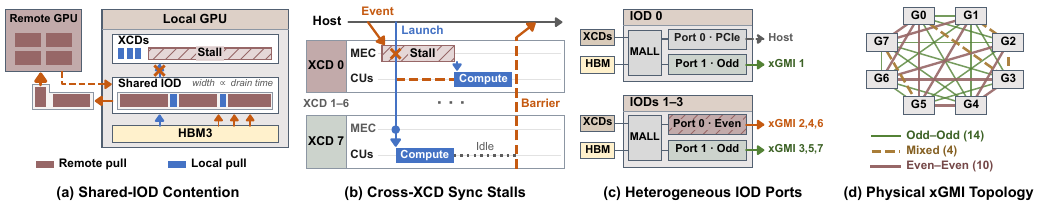}
    \vspace{-0.75\baselineskip}
    \caption{Chiplet architectural factors causing overlap anomalies on MI300X, contrasting Figure~\ref{fig:io-chiplet}-b.}
    \vspace{-0.25\baselineskip}
    \label{fig:moti-concerns}
\end{figure*}

\noindent
{\bf Heterogeneous Chiplet Interconnects.} Data movement among chiplets traverses a Network-on-Interposer~\cite{wang2021network, sharma2025heterogeneous, ayes2025network}, comprising heterogeneous interfaces with distinct bandwidth characteristics. Figure~\ref{fig:io-chiplet}-c illustrates this bandwidth hierarchy. Across eight XCDs, the L1 and L2 caches provide aggregate bandwidths of 38.6 and 25.5 TB/s, respectively, while XCD--IOD, IOD--MEM, and IOD--IOD interconnects provide 6.2, 4.4, and 2.4 TB/s, respectively. Each external xGMI link delivers approximately 50 GB/s of unidirectional payload bandwidth, two orders of magnitude lower than aggregate HBM bandwidth. Local memory accesses and external data transfers share internal IOD datapaths, introducing physical resource dependencies across otherwise distinct operations.

\noindent
{\bf One Logical GPU, Multiple Physical Dies.} Despite this distributed hardware organization, the GPU software stack typically exposes all chiplets as a single logical device, with a unified address space, execution interface, and resource pool. This abstraction simplifies application development but obscures the physical distribution of execution resources, memory hierarchies, and communication paths. As such, operations that appear independent to software may share hardware resources or incur cross-die coordination overhead. As we show next, this abstraction mismatch can drastically degrade the performance of modern LLM serving workloads.

\begin{figure}[!t]
    \centering
    \includegraphics[width=1.0\linewidth]{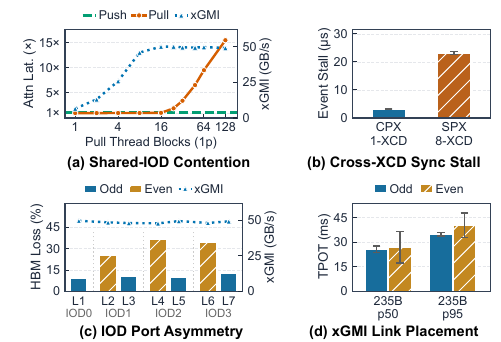}
    \vspace{-0.75\baselineskip}
    \caption{Empirical performance anomalies on MI300X.}
    \vspace{-0.25\baselineskip}
    \label{fig:moti-cliff}
\end{figure}

\subsection{Why LLM Serving Must Account for Chiplet Arch.}
\label{subsec:moti-gap}

Modern LLM serving relies on overlapping computation with data movement across GPUs. Disaggregated prefill--decode (PD) serving transfers KV caches between prefill and decode GPUs, while mixture-of-experts (MoE) inference overlaps expert computation with all-to-all communication. Tensor parallelism (TP) interleaves computation with collectives. These workloads employ CU-driven kernels (e.g., RCCL, MoRI~\cite{amd2025mori}, and custom AllReduce) and zero-CU SDMA engines inside IODs. Communication can originate from the producer (\emph{Push}) or consumer (\emph{Pull}). Production PD systems, e.g., vLLM's NIXL connector~\cite{nvidia2025nixl} and Mooncake~\cite{qin2025mooncake}, use consumer-initiated Pull, while peer-read collectives access remote buffers through CUs. Unlike training~\cite{narayanan2021efficient, chowdhery2023palm}, which typically involves compute-intensive kernels and coarse-grained collectives, LLM serving frequently overlaps short, memory-bound decode kernels with fine-grained communication under stringent latency SLOs. This makes serving particularly sensitive to chiplet-induced performance anomalies, exposing four architectural issues within a single node.

\noindent
{\bf Issue 1: Shared-IOD Contention.} Conventional bandwidth accounting suggests that external communication should have little impact on local computation: a single xGMI link provides approximately 50 GB/s, only 1\% of MI300X's aggregate HBM3 bandwidth (4.4--5.3 TB/s), while all seven links together account for less than 8\%. However, local HBM accesses and external xGMI transfers share IOD resources (Figure~\ref{fig:io-chiplet}-a and Figure~\ref{fig:moti-concerns}-a), causing severe interference under concurrent execution. More surprisingly, interference depends strongly on transfer direction and concurrency. As Figure~\ref{fig:moti-cliff}-a shows, increasing single-peer remote-read (Pull) concurrency from 16 to 24 thread blocks triggers a sharp performance cliff: decode attention jumps +92.2\% at 24 thread blocks and slows by up to 15.5$\times$ (at 128 thread blocks), with HBM bandwidth dropping by 93.6\%, while xGMI throughput remains flat at 50 GB/s. In contrast, four-peer remote writes (Push) sustain 198 GB/s---4$\times$ higher bandwidth---with only 1.07$\times$ attention slowdown. With seven concurrent peers, the Pull congestion threshold shifts earlier, from 16--24 to 8--16 thread blocks per peer, and aggregate xGMI throughput drops by 41\% (\S\ref{subsec:char-d2}).

\noindent
{\bf Issue 2: Cross-XCD Synchronization and Isolation.} MI300X's default Single Partition Mode (SPX) exposes eight XCDs as one logical 304-CU GPU, leading software to assume that CU partitioning and stream isolation suffice to prevent interference. However, XCDs operate with independent hardware schedulers while sharing a GPU-wide completion barrier (Figure~\ref{fig:io-chiplet}-a and Figure~\ref{fig:moti-concerns}-b). Comparing SPX with Core Partition Mode (CPX), which exposes each XCD as an independent 38-CU GPU, reveals two anomalies. First, symmetrically reserving CUs for communication across eight XCDs in SPX (34+4 or 30+8) slows concurrent GEMMs by 11.0--17.8$\times$, whereas isolating communication on one XCD through CPX limits slowdown to 2.5\% (\S\ref{subsec:char-d4-d5}). Second, cross-XCD synchronization and limited hardware command queues introduce execution stalls and runtime instability. Even without data movement, cross-stream event waiters increase compute stalls from 3.3 $\mu$s in CPX to 23.2 $\mu$s in SPX, a 7$\times$ increase (Figure~\ref{fig:moti-cliff}-b, \S\ref{subsec:char-d1}). Oversubscribing hardware queues with dozens of communication streams can further trigger multi-thread submission races and fatal crashes, consistent with warnings from AMD's Primus training framework~\cite{amd2025primus, rocm2025therock}. In our disaggregated PD deployment of 94-layer Qwen3-235B, unmodified multi-stream KV Push transfers repeatedly trigger ROCm HSA queue segmentation faults (\S\ref{subsec:char-d1}, \S\ref{subsec:eval-pd}).

\noindent
{\bf Issue 3: Heterogeneous IOD Ports.} Although MI300X exposes identical xGMI links, heterogeneous IOD ports introduce performance asymmetry. Each IOD integrates two $\times$16 external ports: a configurable combo port (Port~0, \emph{Even}) supporting PCIe Gen5 or xGMI, and a dedicated xGMI port (Port~1, \emph{Odd}). IOD 0 reserves Port~0 for host PCIe, whereas IODs 1--3 use both ports for xGMI, yielding an uneven $\{1,2,2,2\}$ physical link distribution (Figure~\ref{fig:io-chiplet}-a and Figure~\ref{fig:moti-concerns}-c). Probing GPU\,0's seven links under 16-thread-block remote-CU Pull reveals substantial interference differences despite similar sustained xGMI throughput (47.8--49.6 GB/s). As Figure~\ref{fig:moti-cliff}-c shows, Odd links (L1, L3, L5, L7) reduce local HBM bandwidth by only 9.1--12.7\%, whereas Even links (L2, L4, L6) cause 25.4--36.4\% loss, 15--25 percentage points higher on the same IOD. This asymmetry persists under SDMA Pull, reverses with transfer direction on mixed links, and largely disappears under remote Push. Thus, nominal link bandwidth alone masks port-dependent interference (\S\ref{subsec:char-d3}).

\noindent
{\bf Issue 4: Cross-GPU Connectivity and Placement.} The physical organization of IOD ports also shapes cross-GPU connectivity (Figure~\ref{fig:moti-concerns}-d), making logically equivalent communication topologies perform differently. Across the eight-GPU baseboard, the 28 physical xGMI connections comprise 14 Odd--Odd, four mixed Odd--Even, and ten Even--Even connections. As a result, GPU placement and peer selection determine which physical IOD ports and paths carry application traffic. Moreover, under full-GPU memory striping, congestion on a single Even port can propagate across all four IODs, extending localized contention to the entire package. This asymmetry directly affects distributed LLM serving. For example, in unmodified vLLM disaggregated PD serving, placing peers on Even rather than Odd egress links inflates 8-GPU Qwen3-235B Decode p95 TPOT by 15.8\% (35.00$\rightarrow$40.52 ms) with 5.1--7.5$\times$ wider cross-run TPOT 95\% CI width (Figure~\ref{fig:moti-cliff}-d; 2.1--9.8$\times$ across models, \S\ref{subsec:char-d3}, \S\ref{subsec:eval-pd}).

\subsection{Why Root-Cause Characterization Is Needed}
\label{subsec:moti-method}

The anomalies in Figure~\ref{fig:moti-cliff} expose limitations of conventional GPU performance analysis. Hardware specifications and aggregate bandwidth metrics cannot predict interactions among chiplet resources: external traffic consuming 1\% of HBM bandwidth triggers a 15.5$\times$ attention slowdown (at high concurrency); SPX leaves GEMM slowdown at 11.0--17.8$\times$ (vs.\ 2.5\% under CPX) and amplifies synchronization stalls by 7$\times$ compared with single-XCD CPX; and identical xGMI links exhibit 9.1--12.7\% vs.\ 25.4--36.4\% HBM bandwidth loss.

Existing solutions fall short of explaining these behaviors. Conventional GPU profilers expose kernel execution, resource utilization, and hardware counters but provide limited visibility into cross-chiplet dependencies. PingPoint~\cite{ryu2026understanding} enables ACN-native profiling of latency, bandwidth, and congestion but focuses on intra-accelerator communication rather than its interactions with distributed execution, synchronization, and external scale-up and scale-out fabrics. We employ PingPoint to troubleshoot these anomalies but find it cannot pinpoint their root causes. Similarly, GPU optimization techniques orchestrate computation and communication through software-visible abstractions without accounting for chiplet organization. Besides, host-level characterization efforts~\cite{neugebauer2018understanding, li2025understanding} expose interconnect bottlenecks but do not capture their interactions with accelerator-internal resources.

These limitations motivate a systematic root-cause exploration framework examining compute--I/O chiplet interactions, inter-GPU connectivity through I/O chiplets, and data placement and movement during LLM serving. Independent XCD schedulers and shared completion barriers raise questions about synchronization; shared IOD datapaths and copy engines introduce potential contention; heterogeneous IOD ports and cross-GPU wiring warrant investigating link asymmetry; and mismatches between logical partitioning and physical XCD boundaries complicate die isolation. \S\ref{sec:char} presents diagnostic mechanisms across these four dimensions.

\section{Characterizing Chiplet Performance Cliffs}
\label{sec:char}

\subsection{Characterization Methodology}
\label{subsec:char-method}

We develop a systematic methodology to identify architectural sources of performance anomalies in chiplet GPUs. Our approach combines controlled workload composition, architectural perturbation, and fine-grained hardware measurements to isolate resource dependencies and explain their implications.

\noindent
{\bf Experimental Setup.} We conduct experiments on an eight-GPU MI300X server with ROCm~7.2.4, Linux~6.8, and 1.5 TiB of host memory. We co-run representative LLM kernels (BF16 GEMM, MoE grouped GEMM, paged decode attention, and RMSNorm) with communication operations (SDMA, CU-driven peer-to-peer transfers, and RCCL collectives). We develop microbenchmarks to independently exercise L2, MALL, HBM, and hardware command queues to localize interference beyond application-level measurements.

\noindent
{\bf Architectural Controls.} We control three aspects of GPU operation: (1)~\emph{execution}, including queue assignment, stream synchronization, and CU allocation; (2)~\emph{data movement}, including transfer direction, copy engine, and request concurrency; and (3)~\emph{placement}, including XCD assignment, physical xGMI ports, and peer connectivity. We vary these parameters independently to isolate effects and jointly to expose interactions. Switching between SPX and CPX allows us to distinguish intra-XCD behavior from cross-XCD interactions.

\noindent
{\bf Root-Cause Attribution.} We employ three complementary techniques. First, we remove resource dependencies (e.g., eliminating data movement, bypassing caches, and separating hardware queues) to rule out alternative explanations. Second, we instrument XCDs using the shared hardware wall clock to reconstruct distributed execution and identify cross-die scheduling and synchronization stalls. Third, we collect hardware performance counters along the data movement path to trace contention and backpressure across resources. When hardware states are not directly observable, we infer their behavior through controlled experiments and corroborating measurements. We repeat each experiment five times and report the mean and 95\% confidence interval.

\subsection{Cross-XCD Synchronization}
\label{subsec:char-d1}

\begin{figure}[!t]
    \centering
    \includegraphics[width=1.0\linewidth]{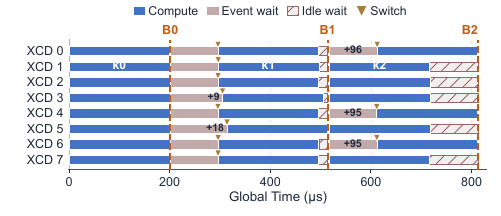}
    \vspace{-0.75\baselineskip}
    \caption{Global 8-XCD trace on a colliding pipe.}
    \vspace{-0.25\baselineskip}
    \label{fig:d1-trace}
\end{figure}

\noindent
{\bf Chiplet Architectural Root Cause.} Chiplet GPUs distribute command scheduling across physically separate compute dies while maintaining unified GPU-level execution semantics. On MI300X, each XCD integrates four hardware command schedulers (MEC pipes), which independently dispatch commands from hardware queues. When multiple active queues share a MEC pipe, the scheduler time-slices among them at command boundaries. Under SPX, however, kernel execution spans multiple XCDs, with completion requiring synchronization across participating XCDs. This architectural mismatch between distributed scheduling and unified completion introduces cross-XCD execution dependencies: a scheduling delay on one XCD can stall subsequent execution across the GPU, even without compute or memory resource contention.

\noindent
{\bf Mitigation Challenges.} Two architectural properties complicate scheduling isolation. First, software has limited control over physical schedulers. ROCm maps software streams round-robin onto four hardware queues per priority, while additional queues share the same four MEC pipes. Thus, neither separate streams nor dedicated queues guarantee scheduling independence. Second, MEC schedulers operate asynchronously across XCDs, causing their phases to diverge. Even with identical command submission orders, XCDs may experience different scheduling delays, while GPU-wide completion prevents unaffected XCDs from progressing independently. Addressing them requires control over both physical scheduler allocation and cross-XCD synchronization.

\noindent
{\bf Performance Impact.} We isolate synchronization-induced interference by blocking a communication stream on an unresolved peer-GPU event on Pipe\,0 while executing identical 201.5\us\ ALU-only kernels on colliding and independent pipes under CPX and SPX. Independent pipes experience negligible slowdown ($\pm$0.01\us). On the colliding pipe, scheduling stalls increase from 3.29\us\ in CPX to 23.17\us\ in SPX (7.0$\times$) with dedicated queues, and from 4.99\us\ to 24.52\us\ (4.9$\times$) with shared queues (Figure~\ref{fig:moti-cliff}-b). These results isolate interference to physical MEC pipe sharing rather than hardware queue aliasing alone. To explain this, we launch eight consecutive 200\us\ kernels with one thread block per XCD and record per-block timestamps using the shared hardware wall clock~\cite{amd-cdna3-isa}. Figure~\ref{fig:d1-trace} shows that thread blocks execute uninterrupted, while MEC schedulers switch queues at kernel boundaries in approximately 95\us\ quanta. Independent scheduling causes cross-XCD phase drift: by k2, five XCDs launch immediately, whereas three incur an additional 95.0--95.9\us\ delay, leaving the former idle at barrier B2. Assuming independent scheduling delays, the probability of encountering a stall increases from $p\approx3.3/95.5\approx3.5\%$ on one XCD to $1-(1-p)^8\approx24.5\%$ across eight XCDs. This model predicts 7.1$\times$ stall amplification, matching the measured 7.0$\times$.

\begin{figure}[!t]
    \centering
    \includegraphics[width=1.0\linewidth]{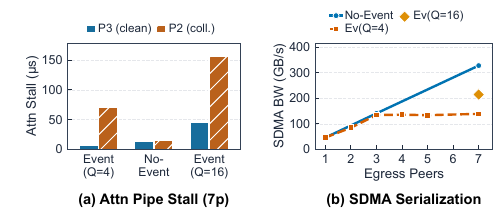}
    \vspace{-0.75\baselineskip}
    \caption{7-peer SDMA overlap: attention stall and serialization.}
    \vspace{-0.25\baselineskip}
    \label{fig:d1-cpx}
\end{figure}

Such amplification degrades compute--communication overlap. Under seven-peer SDMA communication with per-transfer events, decode attention slows by 34--36\% on a colliding pipe versus 3\% on an independent pipe, despite only a 1.9\% increase in on-CU execution time (Figure~\ref{fig:d1-cpx}-a). Meanwhile, event-induced serialization across three MEC pipes limits aggregate SDMA throughput to 134.4--139.5 GB/s beyond three peers (Figure~\ref{fig:d1-cpx}-b). Hardware queue aliasing introduces runtime instability: vLLM's disaggregated Push connector for Qwen3-235B uses 64 communication streams, triggering an HSA queue submission race (SIGSEGV) that we reproduce using direct HIP calls.

\noindent
{\bf System Opportunities.} Chiplet GPUs should decouple execution and synchronization domains from the logical GPU boundary, allowing software to allocate physical scheduling resources and scope synchronization to participating XCDs. Although MI300X provides limited control over these mechanisms under SPX, we explore two alternatives: reducing synchronization dependencies and increasing logical queue parallelism. Removing per-transfer event recording restores aggregate SDMA throughput to 328.4 GB/s (2.4$\times$) and eliminates pipe-dependent attention slowdown, yielding uniform 14.5--15.0\us\ overhead across pipes. Conversely, increasing the hardware queue limit to 16 recovers only 215.0 GB/s while introducing scheduling stalls of 46.6\us\ on the previously unaffected Pipe\,3 and 156.0\us\ on Pipe\,2 (Figure~\ref{fig:d1-cpx}). Results suggest that reducing synchronization dependencies is more effective than increasing logical queue parallelism without expanding physical scheduling resources.

\advice{1}{Systems should manage communication streams according to physical scheduling domains rather than logical hardware queues. Specifically, software should coalesce per-transfer events into coarse-grained synchronization and isolate background communication streams onto dedicated non-compute MEC pipes. Such isolation should be verified through hardware queue probing rather than achieved by increasing the number of logical queues.}

\subsection{Shared-IOD Contention}
\label{subsec:char-d2}

\noindent
{\bf Chiplet Architectural Root Cause.} Chiplet GPUs consolidate local memory accesses and external communication onto shared I/O dies. On MI300X, each IOD serves two XCDs, two HBM stacks, and up to two xGMI links, creating shared datapaths between local computation and remote data movement. The resulting contention depends on transfer direction. Push issues posted writes over xGMI into destination HBM, whereas remote Pull generates read responses that traverse the source GPU's IOD before draining through its 50 GB/s xGMI link. The bandwidth disparity between local memory and external links can cause remote read responses to accumulate in shared IOD queues, potentially blocking local memory accesses from otherwise independent XCDs.

\noindent
{\bf Mitigation Challenges.} Shared-IOD contention undermines conventional compute--communication isolation. Offloading communication to SDMA separates execution resources but leaves IOD datapaths shared. Link utilization masks internal resource pressure. Unlike SDMA engines with hardware-bounded requests, CU-driven communication scales request concurrency with thread-block count. Exceeding the external link's bandwidth-delay product (BDP) can inflate queues without improving throughput. These queues remain invisible to software, complicating detection and control.

\begin{table}[!t]
\centering
\scriptsize
\renewcommand{\arraystretch}{0.86}
\setlength{\aboverulesep}{0.25ex}
\setlength{\belowrulesep}{0.25ex}
\setlength{\tabcolsep}{1.8pt}
\begin{tabular}{L{17.5mm}|R{10.2mm}|R{8.3mm}|R{8.5mm}|R{10.8mm}|R{9.6mm}|R{9.6mm}}
\toprule
\textbf{Victim} & \textbf{Base} & \makecell[r]{\textbf{SDMA}\\\textbf{Push}} & \makecell[r]{\textbf{SDMA}\\\textbf{Pull}} & \makecell[r]{\textbf{CU-Pull}\\\textbf{16b O/E}} & \makecell[r]{\textbf{CU-Pull}\\\textbf{64b 1p}} & \makecell[r]{\textbf{CU-Pull}\\\textbf{64b 7p}} \\
\midrule
MoE Grouped & 179.7\us & \textbf{+0.3\%} & \textbf{+135.7\%} & +26/+73\% & \textbf{+1,856\%} & \textbf{+2,524\%} \\
RMSNorm 256M & 322.0\us & \textbf{+5.4\%} & \textbf{+51.1\%} & +5/+18\% & \textbf{+1,003\%} & \textbf{+1,195\%} \\
Prefill GEMM & 166.4\us & \textbf{+11.2\%} & \textbf{+76.5\%} & +26/+63\% & \textbf{+1,570\%} & \textbf{+1,892\%} \\
Paged Attn 4K & 158.9\us & \textbf{+7.0\%} & \textbf{+50.1\%} & +3/+23\% & \textbf{+868\%} & \textbf{+968\%} \\
HBM Read 512M & 4.48\,TB/s & \textbf{-5.7\%} & \textbf{-42.6\%} & -12/-33\% & \textbf{-91.6\%} & \textbf{-92.0\%} \\
MALL 128M & 4.97\,TB/s & \textbf{-9.2\%} & \textbf{-37.5\%} & -15/-32\% & \textbf{-90.8\%} & \textbf{-92.1\%} \\
\bottomrule
\end{tabular}
\vspace{-0.5\baselineskip}
\caption{Shared-IOD contention by direction/engine (O/E: Odd/Even; 1p/7p: peers).}
\vspace{-0.25\baselineskip}
\label{tbl:d2-direction}
\end{table}

\begin{figure}[!t]
    \centering
    \includegraphics[width=1.0\linewidth]{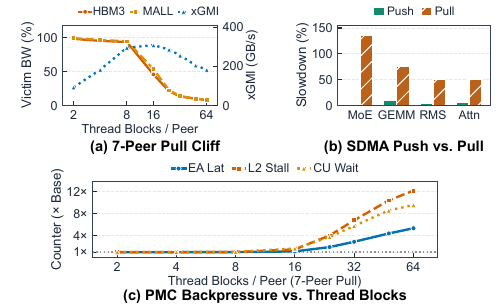}
    \vspace{-0.75\baselineskip}
    \caption{Shared-IOD contention and backpressure.}
    \vspace{-0.25\baselineskip}
    \label{fig:d2-cliff}
\end{figure}

\noindent
{\bf Performance Impact.} We eliminate cross-XCD synchronization stalls and characterize contention across transfer directions, communication engines, and request concurrency. As Table~\ref{tbl:d2-direction} and Figure~\ref{fig:d2-cliff}-b show, seven-peer SDMA Push achieves up to 340.4 GB/s while slowing representative LLM kernels by only 0.3--11.2\%. Despite lower communication throughput (303.6--309.6 GB/s), SDMA Pull slows these kernels by 50.1--135.7\% and reduces HBM and MALL bandwidth by 42.6\% and 37.5\%, respectively. Meanwhile, attention with a 1\,MiB working set residing entirely in private XCD L2 caches experiences negligible slowdown ($<$1\%), localizing interference to memory accesses traversing shared IODs.
CU-driven Pull further exposes a sharp concurrency-dependent performance cliff. A 50 GB/s xGMI link with approximately 600 ns round-trip latency has a BDP of only 30 KiB. Below the concurrency knee, remote reads incur negligible interference: seven-peer Pull with eight thread blocks per peer achieves 296.0 GB/s with only 4.7\% attention slowdown. Crossing the knee (16--24 thread blocks for one peer and 8--16 per peer for seven peers) sharply increases contention. With one peer, xGMI throughput saturates at 50.16 GB/s, consuming only 1.1\% of aggregate HBM bandwidth, yet local HBM bandwidth drops by 57.8\% and attention latency increases by 92.2\%. At 128 thread blocks, HBM bandwidth drops by 93.6\% and attention slows by 15.5$\times$. Across seven peers, MoE grouped GEMM slows by up to 26.2$\times$, while excessive concurrency eventually reduces aggregate xGMI throughput by 41\% (Figure~\ref{fig:d2-cliff}-a).

Hardware counters reveal how contention propagates from shared IODs to XCD execution (Figure~\ref{fig:d2-cliff}-c). Beyond the concurrency knee, external read latency increases by 5.35$\times$, L2 tag-pipeline stalls by 12.2$\times$, and CU wavefront waits by 9.56$\times$. Meanwhile, coherence snoops remain absent and L2 hit rates remain stable (8.91--9.03\%). Bypassing L2 and MALL provides negligible relief, ruling out cache pollution as the primary cause. These measurements suggest that excessive remote reads congest shared IOD return paths, propagating backpressure into local XCD memory accesses. The resulting interference resembles head-of-line blocking, although internal IOD queue occupancy is not directly observable.

\noindent
{\bf System Opportunities.} Two mechanisms can alleviate shared-IOD contention: changing transfer direction and regulating request concurrency. Switching from CU-driven Pull to Push with the same 64-thread-block configuration limits attention slowdown to 9.9\% while achieving 337.9 GB/s across seven peers. For workloads requiring Pull, restricting thread-block concurrency below the observed knee sustains near-saturation xGMI throughput without severe interference. These results suggest that exploiting directional datapath asymmetry and bounding outstanding requests are more effective than maximizing communication parallelism.

\advice{2}{Systems should favor Push over Pull for bulk transfers overlapping computation, regardless of communication engine. When CU-driven Pull is unavoidable, software should cap concurrency below the empirically identified contention knee (e.g., 12 thread blocks for one peer or eight per peer for seven peers on MI300X). Runtimes should prioritize limiting shared-IOD contention over maximizing standalone communication throughput.}

\subsection{Physical Link Asymmetry}
\label{subsec:char-d3}

\noindent
{\bf Chiplet Architectural Root Cause.} Chiplet GPUs distribute external connectivity across physically distinct I/O dies and heterogeneous ports. On MI300X, each IOD integrates a configurable combo port (Even) and a dedicated xGMI port (Odd). IOD 0 reserves its Even port for host PCIe, while the remaining IODs use both ports for xGMI, yielding an uneven $\{1,2,2,2\}$ link distribution. Although these xGMI links expose identical nominal bandwidth, their underlying IOD datapaths exhibit different contention behavior. Mapping xGMI write telemetry across all 56 directed GPU pairs reveals 14 Odd--Odd, four Odd--Even, and ten Even--Even physical connections (Figure~\ref{fig:moti-concerns}-d). As such, communication between GPUs traverses heterogeneous combinations of IOD ports, introducing direction-dependent performance asymmetry.

\noindent
{\bf Mitigation Challenges.} Logical GPU connectivity obscures physical port heterogeneity. Conventional topology-aware placement relies on inter-GPU connectivity, link bandwidth, and latency, none of which captures port-dependent contention. Moreover, reversing communication direction over the same physical link changes the data-serving IOD and its egress port. Identifying favorable communication paths thus requires knowledge of physical port assignments and their interactions with local computation.

\begin{figure}[!t]
    \centering
    \includegraphics[width=1.0\linewidth]{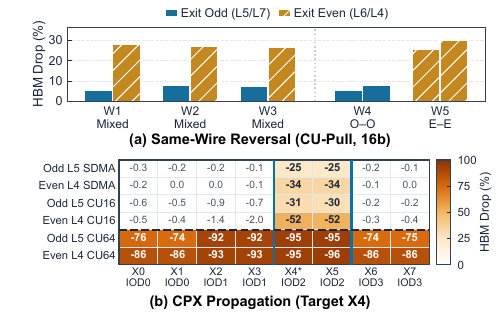}
    \vspace{-0.75\baselineskip}
    \caption{Port asymmetry and cross-IOD contention.}
    \vspace{-0.25\baselineskip}
    \label{fig:d3-parity}
\end{figure}

\noindent
{\bf Performance Impact.} We characterize port-dependent interference using 16-thread-block CU-Pull across three data-serving GPUs (GPUs 0, 1, and~5). Odd egress ports incur only 7.4--8.6\% average HBM slowdown across eight XCDs, whereas Even ports incur 29.0--34.4\% despite comparable xGMI throughput. This asymmetry extends to representative LLM kernels: Even versus Odd ports incur 22.1--23.4\% versus 3.2--4.1\% slowdown for paged attention, 73.2\% versus 25.7\% for MoE grouped GEMM, and 18.4\% versus 5.1\% for RMSNorm (Table~\ref{tbl:d2-direction}). To distinguish port asymmetry from physical wiring effects, we reverse Pull direction across three mixed Odd--Even links. At comparable throughput (49.0--49.7 GB/s), Odd egress reduces local HBM bandwidth by only 5.4--8.1\%, whereas reversing the transfer to Even egress increases bandwidth loss to 26.8--28.3\% (Figure~\ref{fig:d3-parity}-a). The asymmetry persists under SDMA Pull. In contrast, Odd--Odd and Even--Even links exhibit consistently mild and severe interference, respectively, in both directions. Link latency also fails to explain this behavior: on GPU 5, an Even link with 499 ns round-trip latency incurs 30.7\% HBM slowdown, compared with 8.6\% on an Odd link with 594 ns latency. These results suggest asymmetric internal port arbitration, causing Even ports to experience backpressure earlier than Odd ports.

Port asymmetry amplifies shared-IOD contention (\S\ref{subsec:char-d2}). Even egress shifts the CU-Pull contention knee from 16 to 12--14 thread blocks. At 16 thread blocks, Even ports reduce HBM bandwidth by 31--33\%, compared with 11\% for Odd ports. To examine spatial propagation, we execute eight independent HBM workloads under CPX while a peer pulls from XCD 4 on IOD 2. Below the contention knee, interference remains localized to IOD 2, with 52\% and 31\% bandwidth loss under Even and Odd egress, respectively, while other IODs experience less than 2\% loss. At 64 thread blocks, congestion propagates across inter-IOD links, reducing HBM bandwidth by 92\% on IOD 1 and 74--86\% on IODs\,0 and~3 (Figure~\ref{fig:d3-parity}-b). Thus, port asymmetry affects the onset and spatial extent of contention, even across independently partitioned XCDs.

\noindent
{\bf System Opportunities.} Software can exploit physical link asymmetry through topology-aware placement and transfer direction selection. Mapping GPU connectivity to physical ports reveals homogeneous communication paths within the heterogeneous topology, including an all-Odd four-GPU ring $\{0,4,6,1\}$ and an all-Even ring $\{0,5,1,7\}$. Alternatively, switching from Pull to Push largely eliminates port-dependent interference. While SDMA Pull incurs 44.6\% versus 24.5\% slowdown across Even and Odd peer groups, SDMA Push reduces both to 6.2\%. These results expose complementary opportunities to avoid unfavorable physical paths or reduce their sensitivity to port asymmetry.

\advice{3}{Systems should account for IOD connectivity and port asymmetry in communication planning. Map Pull-based prefill--decode pairs and sub-full-mesh collective rings onto Odd xGMI ports (e.g., $\{0,4,6,1\}$). When placement is constrained, favor Push or cap Pull concurrency below port-specific contention thresholds.}

\subsection{Die-Level Isolation}
\label{subsec:char-d4-d5}

\noindent
{\bf Chiplet Architectural Root Cause.} Chiplet GPUs distribute compute resources and private caches across separate dies, introducing hierarchical resource-sharing domains. While conventional GPU overlap techniques reserve a subset of compute units for communication, MI300X's SPX mode enforces symmetric CU masking across eight XCDs. Software cannot dedicate one XCD to communication and the remaining seven to computation. Instead, it must partition CUs identically within each XCD (e.g., 34+4 or 30+8), forcing computation and communication to share every XCD's private 4 MiB L2 cache. This mismatch between logical CU partitioning and physical cache boundaries undermines isolation.

\noindent
{\bf Mitigation Challenges.} Conventional resource partitioning cannot eliminate interference within shared XCD caches. Increasing the number of dedicated communication CUs reduces compute resources without providing cache isolation. Conversely, throttling communication concurrency sacrifices collective throughput. Although CPX enables physical XCD isolation, it exposes each XCD as an independent logical GPU, constraining workload placement and partitioning.

\begin{figure}[!t]
    \centering
    \includegraphics[width=0.795\linewidth]{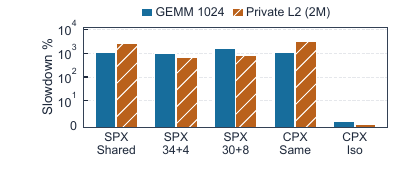}
    \vspace{-0.75\baselineskip}
    \caption{Compute--communication isolation under SPX/CPX.}
    \vspace{-0.25\baselineskip}
    \label{fig:d4-cpx}
\end{figure}

\noindent
{\bf Performance Impact.} We quantify the effectiveness of CU partitioning by overlapping GEMM and L2 microbenchmarks with a 64-thread-block communication stressor. Under SPX, sharing CUs slows GEMM and L2 accesses by 11.5$\times$ and 26.9$\times$, respectively (Figure~\ref{fig:d4-cpx}). Symmetric CU partitioning provides limited relief: the 34+4 configuration incurs 11.0$\times$ GEMM and 8.0$\times$ L2 slowdown, while the 30+8 configuration increases GEMM slowdown to 17.8$\times$, compounded by a 72.3\% standalone wave-quantization penalty. To isolate per-XCD shared resources, we switch to CPX. Co-locating them on one XCD reproduces severe interference (11.8$\times$ GEMM and 32.4$\times$ L2 slowdown), whereas separate XCDs (isolating private L2 caches and per-XCD pipelines) cut slowdown to 2.5\% and $-0.1\%$, respectively. Effective isolation thus requires respecting physical XCD boundaries rather than symmetric CU masking alone. This limitation affects collective overlap. Overlapping eight-GPU RCCL All-to-All (128 MiB at 198 GB/s) with GEMM increases computation and communication latency by 54.1\% and 53.3\%, respectively, making concurrent execution 6\% slower than sequential execution. Conventional tuning mechanisms provide limited benefits: throttling RCCL channels reduces communication bandwidth by 76--92\%, while symmetric CU masking sacrifices 36--53\% without isolating L2 caches.

\noindent
{\bf System Opportunities.} Unlike the preceding architectural issues, die-level isolation cannot be achieved through software configuration under SPX alone. Two alternatives remain: offloading communication from XCDs to dedicated SDMA engines and physically separating computation and communication through CPX. The former avoids communication-induced contention within private XCD caches while preserving the unified GPU abstraction; the latter enables physical isolation when workload shards fit within individual XCDs. Supporting asymmetric per-XCD CU allocation could combine these benefits without requiring logical GPU partitioning.

\advice{4}{Under SPX, avoid CU-sliced compute--communication overlap, as neither symmetric CU masking nor channel throttling isolates XCD caches. Favor SDMA Push or require XCD isolation through CPX or asymmetric per-XCD masking when supported.}

\section{Design Guidelines for Chiplet-Aware LLM Serving}
\label{sec:design}

Synthesizing the design implications (\S\ref{sec:char}), we develop three guidelines for chiplet-aware LLM serving: selecting resource-efficient transports, coordinating execution across chiplets, and respecting physical resource boundaries. They rethink how serving systems initiate, coordinate, and place communication to maximize effective compute--communication overlap. We demonstrate their applicability across disaggregated PD, MoE, and tensor-parallel serving (\S\ref{sec:eval}).

\subsection{Guideline 1: Select Resource-Efficient Transports}
\label{subsec:design-transport}

\noindent
{\bf Design Principle.} Serving systems should select communication transports according to physical data paths and resource dependencies rather than application-level communication semantics. Our characterization shows that logically equivalent transfers induce substantially different interference depending on transfer direction (\S\ref{subsec:char-d2}) and communication engine (\S\ref{subsec:char-d4-d5}). Transport selection should jointly consider these dimensions and their interactions with concurrent computation, maximizing effective compute--communication overlap rather than standalone communication throughput.

\noindent
{\bf Design Mechanisms.} First, serving systems should decouple buffer ownership from transfer initiation. Despite equivalent transfer semantics, Push and Pull exercise different physical datapaths. Pull generates outbound read responses that contend with local memory accesses at the data-serving IOD, even under zero-CU SDMA, whereas Push uses posted writes to alleviate contention. Second, serving systems should offload communication from shared compute resources. Existing overlap systems (e.g., NanoFlow, Flux, and DeepSeek-V3) reserve SMs/CUs for communication. Under SPX, symmetric CU masking cannot isolate private 4\,MiB XCD L2 caches, incurring 11.0--17.8$\times$ GEMM slowdown. SDMA Push bypasses XCD execution resources and private caches while mitigating shared-IOD contention. Third, serving systems should account for interference when enabling overlap. Neither symmetric CU masking nor channel throttling eliminates shared-L2 interference under SPX, making concurrent eight-GPU RCCL All-to-All and GEMM execution 6\% slower than sequential execution (\S\ref{subsec:char-d4-d5}). Overlap should therefore be enabled only when hidden communication latency outweighs additional execution and synchronization costs.

\noindent
{\bf System Integration.}
Disaggregated PD connectors (e.g., NIXL, Mooncake, and MoRIIO) provide a concrete opportunity to decouple buffer ownership from transfer initiation. Although Decode workers manage paged KV-cache slots, they need not initiate data movement. We retain Decode-side slot allocation while introducing a producer-initiated data plane: Decode allocates KV slots and returns destination offsets and IPC handles during the handshake, allowing Prefill to stream KV layers through zero-CU \code{hipMemcpyAsync} Push. This preserves existing KV-cache management semantics while avoiding unfavorable Pull datapaths. For MoE serving, the same principle motivates SDMA-based Push transports for overlapping expert computation with All-to-All communication. When collective operations require CU-driven communication, serving systems should regulate request concurrency (Guideline~2) or exploit physical XCD isolation (Guideline~3).

\subsection{Guideline 2: Coordinate Execution Across Chiplets}
\label{subsec:design-coordination}

\noindent
{\bf Design Principle.} Logical parallelism does not necessarily translate into physical concurrency on chiplet GPUs. Oversubscribing scheduling resources amplifies cross-XCD synchronization stalls (\S\ref{subsec:char-d1}), while excessive requests congest shared IOD datapaths (\S\ref{subsec:char-d2}). Serving systems should coordinate stream placement, synchronization granularity, and communication concurrency according to physical availability.

\begin{figure*}[!t]
    \centering
    \includegraphics[width=1.0\linewidth]{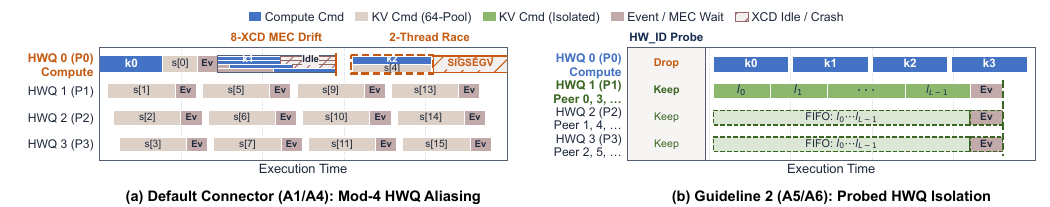}
    \vspace{-0.75\baselineskip}
    \caption{MEC pipe isolation and request-boundary event coalescing.}
    \vspace{-0.25\baselineskip}
    \label{fig:design-d1-pipe}
\end{figure*}

\noindent
{\bf Design Mechanisms.} Execution coordination begins by mapping software streams onto physical scheduling domains. Independent streams or hardware queues may share a MEC pipe, undermining scheduling isolation. Under SPX, local scheduling delays propagate across XCDs through GPU-wide completion barriers, while excessive stream allocation (e.g., 64 streams) introduces compute-pipe collisions and multi-thread submission races (Figure~\ref{fig:design-d1-pipe}-a). Hardware probing enables communication streams to occupy non-compute pipes and multiplex transfers across peers. Command submission should then respect physical datapath capacity. Increasing CU-Pull concurrency beyond the BDP knee inflates queues and propagates backpressure without improving xGMI throughput. Systems should bound concurrency below profiled thresholds (e.g., $\leq$12 thread blocks/link for one peer and $\leq$8 thread blocks/peer for seven peers on MI300X). Finally, completion notification should exploit FIFO ordering to coalesce events at application-relevant boundaries, avoiding cross-XCD barriers and event-induced SDMA serialization.

\begin{algorithm}[!t]
\caption{Compute-Isolated KV Stream Placement}
\label{alg:hwq-place}
\scriptsize
\begin{algorithmic}[1]
\Require HW queues $M$, compute streams $S_{\text{comp}}$, $K$ peers
\State $\text{used} \gets \{\textproc{ProbePipe}(s) \mid s \in S_{\text{comp}}\}$;\; $\text{clean} \gets [\;]$ \Comment{read \code{HW\_ID}}
\For{$j = 1 \dots M$} \Comment{probe all $M$ queues before freeing}
    \State $s \gets \textproc{CreateStream}()$;\; $p \gets \textproc{ProbePipe}(s)$
    \State \textbf{if} $p \notin \text{used}$ \textbf{then} $\text{clean}.\text{append}(s)$;\; $\text{used}.\text{add}(p)$
\EndFor
\State $\text{stream}[i] \gets \text{clean}[i \bmod |\text{clean}|]$ for each peer $i \in [0, K)$
\Procedure{PushKV}{$i, \text{layers}[0..L{-}1]$} \Comment{1 writer/queue}
    \State \textbf{for} $\ell = 0 \dots L{-}1$ \textbf{do} \code{hipMemcpyAsync}(layers[$\ell$], $\text{stream}[i]$) \Comment{0-CU SDMA}
    \State \code{hipEventRecord}(ev, $\text{stream}[i]$) \Comment{1 event/req}
\EndProcedure
\end{algorithmic}
\end{algorithm}

\noindent
{\bf System Integration.} Algorithm~\ref{alg:hwq-place} implements execution coordination in vLLM's KV-transfer connector through a lightweight HIP/Python hook without modifying vLLM's core engine or the ROCm driver. At startup, each worker probes runtime-dependent MEC pipe assignments of PyTorch~\cite{ansel2024pytorch2} compute streams (Pipe~3 for TP=1; Pipe~0 for TP=2/4) using a one-thread \code{HW\_ID} kernel. It probes $M$ candidate streams and releases those sharing compute pipes. Remote peers share retained non-compute queues through round-robin or least-loaded assignment, with one host writer per queue. This eliminates observed compute-pipe aliasing and multi-thread queue races across TP=1--4, with $O(M)$ initialization and $O(1)$ per-request round-robin assignment. All $L$ KV layers targeting peer $i$ execute in FIFO order on $\text{stream}[i]$, followed by one recycled timing-disabled event. This reduces event barriers by 48--94$\times$, mitigates SDMA serialization, and preserves bit-accurate generation (Figure~\ref{fig:design-d1-pipe}-b). CU-driven EP/TP collectives can similarly regulate thread-block counts according to profiled contention thresholds.

\subsection{Guideline 3: Respect Physical Resource Boundaries}
\label{subsec:design-placement}

\noindent
{\bf Design Principle.} Logical resource partitioning and GPU connectivity obscure physical resource-sharing boundaries on chiplet GPUs. Symmetric CU partitioning fails to isolate private XCD caches (\S\ref{subsec:char-d4-d5}), while nominally equivalent xGMI links exhibit asymmetric interference (\S\ref{subsec:char-d3}). Serving systems should align computation and communication placement with physical die boundaries and inter-GPU connectivity.

\noindent
{\bf Design Mechanisms.} Within a GPU, effective compute--communication isolation requires partitioning at physical die boundaries rather than individual CUs. Under SPX, symmetric CU masking distributes communication across all eight XCDs, leaving their private L2 caches shared. CPX instead enables physical isolation by exposing individual XCDs as independent logical GPUs, reducing GEMM slowdown from 11.8$\times$ to 2.5\% and eliminating observed L2 interference. Across GPUs, communication placement should account for physical link attachment and direction-dependent contention. MI300X's uneven $\{1,2,2,2\}$ xGMI link distribution across four IODs produces three connection types: Odd--Odd, Mixed, and Even--Even. Despite comparable link bandwidth, Pull transfers through Even egress ports induce substantially greater shared-IOD contention. Systems should expose physical IOD connectivity and port parity to guide GPU selection and rank assignment.

\noindent
{\bf System Integration.} Rather than assigning GPUs by contiguous logical IDs, serving orchestrators should probe physical xGMI connectivity at node startup and expose a lightweight topology map to the serving router. For TP/EP instances, the orchestrator maps sub-full-mesh collective rings onto all-Odd links (e.g., $\{0,4,6,1\}$). For disaggregated PD, it aligns Prefill--Decode peer ranks across single-GPU and multi-rank TP pools to favor Odd egress ports for Pull transfers. When favorable placement is unavailable, systems can switch transfer direction (Guideline~1) or regulate concurrency (Guideline~2). Within each GPU, serving runtimes should exploit CPX isolation when workload shards fit within individual XCDs; otherwise, they should retain SPX and favor CU-offloaded communication. This limitation motivates asymmetric per-XCD CU masking, allowing runtimes to dedicate physical XCDs to communication without partitioning the logical GPU (\S\ref{sec:disc}).

\section{Evaluation}
\label{sec:eval}

\subsection{Experimental Methodology}
\label{subsec:eval-exp}

\noindent
{\bf Testbed and Workloads.} All experiments run on our eight-GPU MI300X node (stock clocks, SPX/NPS1) using the official ROCm~7.2.4 vLLM~0.28.1 container, with HIP Graphs enabled and prefix caching disabled. We evaluate four open-weight models spanning dense, GQA-MoE, and MLA-MoE architectures: Qwen3-30B-A3B-FP8 (48 layers, 128 experts), Llama-3.3-70B-Instruct-FP8-KV~\cite{grattafiori2024llama3} (80 layers, 68 GiB), Qwen3-235B-A22B-FP8 (94 layers, 128 experts, 223 GiB), and DeepSeek-V3-0324 (671B, 61 layers, 256 experts, 642 GiB). We deploy four-GPU 3P+1D instances for Qwen3-30B and Llama-3.3-70B ($c=24$), eight-GPU 3P(TP2)+1D(TP2) instances for Qwen3-235B ($c=32$), and eight-GPU 1P(TP4)+1D(TP4) instances for DeepSeek-V3 ($c=16$), generating 64 output tokens per request.

\noindent
{\bf Baselines and Comparisons.} We compare against official non-disaggregated vLLM configurations (TP4+EP4, DP4+EP4, and DP4) where applicable. All PD runs use vLLM's built-in MoRIIOConnector~\cite{amd2025mori} over xGMI in Pull (\code{READ}) or built-in Push (\code{WRITE}) mode. We compare six configurations: A1 (Even+Pull), the baseline; A2 (Even+Push, Guideline~1); A3 (Odd+Pull, Guideline~3); A4 (Odd+Push, Guidelines~1+3); A5 (Even+Pull + Pipe/Ev, Guideline~2); and A6 (Odd+Push + Pipe/Ev, all guidelines). Pipe/Ev implements hardware-probed MEC isolation and request-boundary event coalescing over zero-CU SDMA transfers.

\noindent
{\bf Metrics.} We report total throughput (input and output tokens), time to first token (TTFT), and time per output token (TPOT). Unless noted, each configuration runs five rounds, reporting throughput with 95\% confidence intervals (CIs) and p50/p95 latencies. Both eight-GPU models run three rounds. Experiments use unmodified vLLM with our lightweight HIP/Python connector extension where applicable.

\subsection{End-to-End Serving Performance}
\label{subsec:eval-pd}

\begin{table*}[!t]
\centering
\scriptsize
\renewcommand{\arraystretch}{0.88}
\setlength{\aboverulesep}{0.28ex}
\setlength{\belowrulesep}{0.28ex}
\setlength{\tabcolsep}{4.5pt}
\begin{tabular}{L{32mm}|L{35mm}|R{22mm}|R{25mm}|R{27mm}}
\toprule
\textbf{Model \& Setup} & \textbf{vLLM 0.28.1 Config} & \textbf{Total (tok/s)} & \textbf{TTFT p50 (p95)} & \textbf{TPOT p50$\pm$CI (p95)} \\
\midrule
\multirow{3}{*}{\begin{tabular}[c]{@{}l@{}}\textbf{Qwen3-30B MoE}\\[-0.4pt]4 GPU (PD: 3P+1D)\\[-0.4pt]2K$\rightarrow$64, $c$=24\end{tabular}}
 & Official TP4+EP4 & 48,635$\pm$276 & 443.4 (676.9) & 9.53$\pm$0.07 (13.14) \\
 & \textbf{A1:} Even+Pull & 41,365$\pm$9,043 & 699.3 (771.0) & 8.66$\pm$0.88 (15.06) \\
 & \textbf{A4:} Odd+Push & \textbf{50,428$\pm$3,159} & \textbf{323.4 (661.6)} & \textbf{8.22$\pm$0.30 (8.59)} \\
\midrule
\multirow{5}{*}{\begin{tabular}[c]{@{}l@{}}\textbf{Qwen3-30B MoE}\\4 GPU (PD: 3P+1D)\\8K$\rightarrow$64, $c$=24\end{tabular}}
 & Official DP4+EP4 & 46,001$\pm$8,514 & 2,104.1 (3,597.5) & 33.33$\pm$14.86 (60.16) \\
 & \textbf{A1:} Even+Pull & 58,961$\pm$12,630 & 2,470.3 (2,849.5) & 13.33$\pm$3.13 (35.05) \\
 & \textbf{A5:} Even+Pull + Pipe/Ev & 62,643$\pm$9,916 & 2,134.1 (2,723.4) & 13.24$\pm$3.43 (35.33) \\
 & \textbf{A4:} Odd+Push & 80,375$\pm$11,347 & 1,477.0 (2,305.9) & \textbf{8.24$\pm$0.57 (9.08)} \\
 & \textbf{A6:} Odd+Push + Pipe/Ev & \textbf{87,894$\pm$8,715} & \textbf{1,245.9 (2,057.8)} & 8.40$\pm$0.75 (9.19) \\
\midrule
\multirow{5}{*}{\begin{tabular}[c]{@{}l@{}}\textbf{Llama-3.3-70B}\\4 GPU (PD: 3P+1D)\\2K$\rightarrow$64, $c$=24\end{tabular}}
 & Official DP4 & 13,373$\pm$626 & 1,726.2 (2,424.2) & 26.34$\pm$2.39 (51.63) \\
 & \textbf{A1:} Even+Pull & 8,857$\pm$1,486 & 2,794.1 (4,255.1) & 40.74$\pm$5.83 (59.89) \\
 & \textbf{A5:} Even+Pull + Pipe/Ev & 9,461$\pm$385 & 2,662.9 (3,619.6) & 38.28$\pm$4.81 (57.17) \\
 & \textbf{A4:} Odd+Push & 9,738$\pm$124 & 2,864.2 (3,445.0) & 33.77$\pm$1.50 (35.22) \\
 & \textbf{A6:} Odd+Push + Pipe/Ev & \textbf{11,409$\pm$493} & \textbf{1,960.8 (2,857.1)} & \textbf{30.32$\pm$2.31 (34.90)} \\
\midrule
\multirow{4}{*}{\begin{tabular}[c]{@{}l@{}}\textbf{Qwen3-235B MoE}\\8 GPU, 3P+1D(TP2)\\8K$\rightarrow$64, $c$=32, $n$=3\end{tabular}}
 & \textbf{A1:} Even+Pull & 28,613$\pm$264 & \textbf{6,401.8} (8,467.4) & 27.02$\pm$9.50 (40.52) \\
 & \textbf{A3:} Odd+Pull & 28,691$\pm$311 & 6,516.1 (8,577.0) & 25.78$\pm$1.85 (35.00) \\
 & \textbf{A4:} Odd+Push & Crash & Crash & Crash \\
 & \textbf{A6:} Odd+Push + Pipe/Ev & \textbf{28,915$\pm$235} & 6,752.4 \textbf{(8,344.3)} & \textbf{17.57$\pm$2.30 (18.57)} \\
\midrule
\multirow{3}{*}{\begin{tabular}[c]{@{}l@{}}\textbf{DeepSeek-V3 671B}\\[-0.4pt]8 GPU, 1P+1D(TP4)\\[-0.4pt]8K$\rightarrow$64, $c$=16, $n$=3\end{tabular}}
 & \textbf{A1:} Even+Pull & 9,613$\pm$463 & \textbf{11,551.3} (12,615.0) & 15.87$\pm$1.81 (21.80) \\
 & \textbf{A4:} Odd+Push & 8,907$\pm$889 & 13,612.1 (20,404.6) & 15.68$\pm$0.37 (24.58) \\
 & \textbf{A6:} Odd+Push + Pipe/Ev & \textbf{9,650$\pm$42} & 12,134.3 \textbf{(12,232.3)} & \textbf{15.68$\pm$0.05 (15.89)} \\
\bottomrule
\end{tabular}
\vspace{-0.45\baselineskip}
\caption{End-to-end vLLM disaggregated PD serving across 30B--671B models (latencies in ms).}
\vspace{-0.25\baselineskip}
\label{tbl:eval-pd}
\end{table*}

Table~\ref{tbl:eval-pd} summarizes end-to-end serving performance across four models under identical GPU budgets. On Qwen3-30B with 2K prompts, unmodified PD (A1) trails official TP4+EP4 by 14.9\% in throughput and increases p50 TTFT by 57.7\% and p95 TPOT from 13.14 to 15.06 ms. Combining transport selection and physical placement (A4) improves throughput by 21.9\% over A1 and reduces p95 TPOT by 34.6\% relative to official TP4+EP4. At 8K, applying all three guidelines (A6) achieves 87,894\,tok/s, improving throughput by 49.1\% over A1 and 1.91$\times$ over official DP4+EP4, with 6.5$\times$ lower p95 TPOT. On dense Llama-3.3-70B, the 3P+1D configuration trades throughput for Decode isolation, yet A1 increases p95 TPOT from 51.63 to 59.89 ms relative to official DP4. A6 restores this latency advantage, improving throughput by 28.8\% over A1 and reducing p95 TPOT by 32.4\% relative to official DP4, despite 14.7\% lower throughput.

For larger models requiring tensor-parallel PD instances, the benefits concentrate in tail latency and execution reliability. On Qwen3-235B, A6 sustains 28,915\,tok/s without the runtime crashes observed under uncoordinated Push (A4), reducing p95 TPOT by 54.2\% relative to A1. On DeepSeek-V3, A6 matches A1's throughput while reducing p95 TPOT by 27.1\% and narrowing throughput CI width by 11$\times$. These results demonstrate that chiplet-aware communication improves throughput--latency trade-offs and reliability of PD serving across model architectures and parallelism configurations.

\subsection{Effectiveness of Transport Selection}
\label{subsec:eval-transport}

Guideline~1 selects communication transports according to physical datapaths and resource dependencies. On Qwen3-30B with 8K prompts, replacing Even+Pull (A1) with Odd+Push (A4) increases throughput from 58,961 to 80,375 tok/s and reduces p95 TPOT from 35.05 to 9.08 ms (Table~\ref{tbl:eval-pd}). On Llama-3.3-70B, A4 similarly reduces p95 TPOT from 59.89 to 35.22 ms. Although A4 also changes placement, Even+Push and Odd+Push achieve comparable throughput across all four models (0.97--1.02$\times$), consistent with Push alleviating shared-IOD outbound read contention (\S\ref{subsec:char-d2}) and reducing sensitivity to port asymmetry (\S\ref{subsec:eval-placement}).

However, transport selection alone does not guarantee effective overlap. On DeepSeek-V3, uncoordinated Push under Even (A2) and Odd (A4) placement reduces throughput by 7.3--8.6\% relative to Pull, while Prefill-side 64-stream contention increases p95 TTFT by 61.7\% under A4 to 20.4\,s. On Qwen3-235B, uncoordinated Push crashes with an HSA queue-aliasing SIGSEGV (\S\ref{subsec:char-d1}). Moving communication initiation from Decode to Prefill exposes compute-intensive Prefill execution to scheduling interference. Realizing the benefits of resource-efficient transports therefore requires coordination across physical scheduling domains.

\subsection{Effectiveness of Execution Coordination}
\label{subsec:eval-coordination}

We isolate execution coordination by enabling MEC pipe isolation and event coalescing while retaining Pull and Even placement (A1 vs.\ A5). To control for connector modifications, we evaluate a D1-ON hook retaining 64 streams and per-layer events, achieving 8,704$\pm$1,216 tok/s on Llama-3.3-70B and 55,017$\pm$13,609 tok/s on Qwen3-30B. Relative to A1, A5 improves throughput by 6.8\% and 6.2\%, respectively, but Pull-induced contention limits tail latency improvements. Under Push, execution coordination (A6) eliminates observed compute-pipe collisions across all three Llama-3.3-70B Prefill GPUs, improving throughput by 17.2\% over A4 and reducing p50/p95 TTFT by 31.5\%/17.1\%. A pipe-only ablation retaining 80 events on one non-compute pipe achieves 11,330$\pm$478 tok/s, accounting for approximately 95\% of the throughput improvement. Coalescing 80 events into one further reduces p50 TTFT by 8.4\%, demonstrating the distinct benefits of scheduler isolation and synchronization reduction.

The importance of execution coordination becomes more pronounced under tensor parallelism. On DeepSeek-V3, moving communication streams from compute Pipe~0 to non-compute Pipe~3 across all four TP4 Prefill ranks and recording one event per request improves throughput by 8.3\% over A4, narrows throughput CI width by 21$\times$, and reduces p95 TTFT and TPOT by 40.1\% and 35.4\%, respectively. On 94-layer Qwen3-235B, both uncoordinated Push and the D1-ON control crash with an HSA queue-aliasing SIGSEGV. Coordinating execution across physical scheduling domains enables A6 to run without observed crashes or throttling while reducing p50/p95 TPOT by 35.0\%/54.2\% relative to A1. Execution coordination is thus critical not only for efficient overlap but also for reliable tensor-parallel PD serving.

\subsection{Effectiveness of Physical Resource Placement}
\label{subsec:eval-placement}

\begin{figure}[!t]
    \centering
    \includegraphics[width=1.0\linewidth]{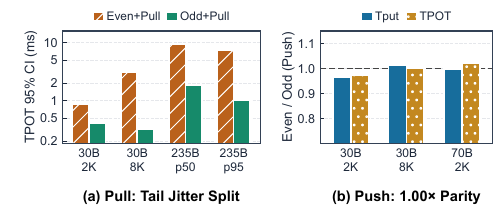}
    \vspace{-0.75\baselineskip}
    \caption{End-to-end impact of physical port placement on serving performance under Pull and Push.}
    \vspace{-0.45\baselineskip}
    \label{fig:eval-pd-oddeven}
\end{figure}

\begin{figure}[!t]
    \centering
    \includegraphics[width=1.0\linewidth]{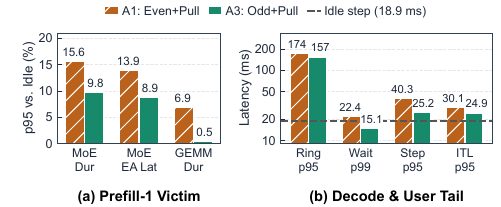}
    \vspace{-0.75\baselineskip}
    \caption{Live 8-GPU Qwen3-235B serving: causal attribution of physical port placement benefits (A1 vs.\ A3).}
    \vspace{-0.45\baselineskip}
    \label{fig:eval-235b-attr}
\end{figure}

The end-to-end benefits of physical resource placement depend on communication direction and transfer frequency. Although continuous microbenchmarks reveal interference differences between Even and Odd ports (\S\ref{subsec:char-d3}), intermittent KV transfers dilute their impact on aggregate throughput, while Push alleviates outbound read-response contention (Figure~\ref{fig:eval-pd-oddeven}-b). Under Pull, Odd-port placement narrows TPOT CI widths by 2.1--9.8$\times$ on Qwen3-30B and Qwen3-235B (Figure~\ref{fig:eval-pd-oddeven}-a). On Qwen3-235B, swapping two Decode TP ranks (GPUs~1 and~3) redirects all six Decode KV-transfer ports from Even to Odd, increases Odd-port usage across Prefill from two to five of six ports, and converts Prefill groups P1 and P2 from Even--Even to Odd--Odd connections. This zero-code change (A1 to A3) reduces p95 TPOT by 13.6\% and narrows p95/p50 TPOT CI widths by 7.5$\times$/5.1$\times$.

To explain these improvements, we trace three rounds of Qwen3-235B serving (192 requests and 11,904 streamed token intervals per configuration). Approximately 95\% of Decode steps have no active KV Pull and exhibit nearly identical median latency (18.94 vs.\ 18.91 ms), whereas all observed client inter-token latency (ITL) intervals above 40 ms overlap steps with active Pulls (Figure~\ref{fig:eval-235b-attr}-b). Odd-port placement reduces p95 event-slot reuse waits from 173.9 to 156.7 ms and p99 per-layer KV-load barrier waits from 22.4 to 15.1 ms, lowering Decode inter-step p95 from 40.3 to 25.2 ms and client p95 ITL from 30.11 to 24.85 ms. Profiling 10,718 compute dispatches per configuration on Prefill group P1 further reveals that Odd--Odd placement reduces p95 overlap-induced inflation in MoE read-queue latency (13.9\% to 8.9\%), MoE execution duration (15.6\% to 9.8\%), and dense GEMM duration (6.9\% to 0.5\%) (Figure~\ref{fig:eval-235b-attr}-a). These results connect reduced shared-IOD interference at Prefill to shorter KV-transfer waits at Decode. However, extreme event-pool wraparound stalls persist, with nearly unchanged counts of ITL intervals above 100 ms (393 vs.\ 391). Combining physical placement with transport selection and execution coordination (A6) further reduces request-level p95 TPOT to 18.57 ms.

\subsection{Scalability Across Serving Configurations}
\label{subsec:eval-scale}

\begin{figure}[!t]
    \centering
    \includegraphics[width=1.0\linewidth]{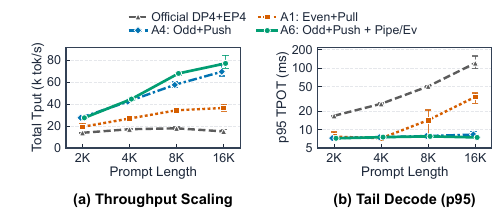}
    \vspace{-0.75\baselineskip}
    \caption{Context-length scaling of end-to-end Qwen3-30B disaggregated PD serving (2K--16K, $c=8$).}
    \vspace{-0.45\baselineskip}
    \label{fig:eval-pd-scale}
\end{figure}

To examine scalability with communication volume, we sweep Qwen3-30B prompt length from 2K to 16K at concurrency $c=8$ (vs.\ $c=24$ in Table~\ref{tbl:eval-pd}), raising per-request KV volume from 0.19 to 1.50 GiB (three rounds, mean and min--max). Figure~\ref{fig:eval-pd-scale} shows that official DP4+EP4 stalls behind Prefill chunks under lockstep EP=4, yielding 15.2k tok/s and 121.5 ms p95 TPOT at 16K. Unmodified PD (A1) saturates at 36.6k\,tok/s while p95 TPOT rises 4.7$\times$ beyond 4K to 34.1\,ms. Combining transport selection and physical placement (A4) reaches 69.7k tok/s at 16K, and execution coordination (A6) adds 5.6\%, 18.0\%, and 10.9\% at 4K, 8K, and 16K, reaching 77.2k tok/s at 16K (2.11$\times$ over A1 and 5.08$\times$ over DP4+EP4). Moreover, A6 holds p95 TPOT within 7.21--7.75 ms across contexts---7.45 ms at 16K (16.3$\times$ lower than DP4+EP4)---sustaining overlap as KV volume grows.

Scaling model size and tensor parallelism shifts the benefits from throughput toward latency and execution reliability (Table~\ref{tbl:eval-pd}). Across Qwen3-235B and DeepSeek-V3, A6 maintains throughput within 1.1\% of A1 while reducing p95 TPOT by 27.1--54.2\%. Even+Push with execution coordination achieves throughput within 1.6\% of A6 on both models, indicating that transport selection and execution coordination relax physical placement constraints. These results demonstrate the applicability of our guidelines across models spanning 30B--671B parameters and serving instances transitioning from single-GPU workers to multi-GPU tensor-parallel configurations.

\section{Discussion and Related Work}
\label{sec:disc}
\label{sec:related}

\noindent
{\bf Architectural Generality.} Although our characterization focuses on MI300X, emerging multi-die accelerators, including AMD MI350X/MI455X, NVIDIA Blackwell/Rubin, Google TPU, and AWS Trainium, introduce similar considerations. Cross-die synchronization, shared-datapath contention, and resource-isolation failures may arise wherever logical accelerator abstractions conceal distributed resources. While manifestations, such as Even/Odd port asymmetry, are architecture-dependent, our characterization methodology and design guidelines provide the basis for investigating these systems.

\noindent
{\bf Limitations and Future Work.} We evaluate single-node PD serving, leaving multi-node and overlapped MoE/TP collectives to future work. Findings motivate hardware--software co-design, including asymmetric per-XCD partitioning, IOD telemetry, and topology-aware communication regulation.

\noindent
{\bf Chiplet Architecture and Interconnect Characterization.} MGvm~\cite{pratheek2022designing}, GRIT~\cite{wang2024grit}, and CLAP~\cite{park2025leveraging} optimize chiplet memory locality, while PingPoint~\cite{ryu2026understanding} characterizes accelerator chiplet networks. Studies examine heterogeneous CPU interconnects~\cite{an2025server,agarwal2026tina} and PCIe/CXL performance~\cite{neugebauer2018understanding,li2025understanding,vuppalapati2024understanding}. Unlike prior work, we characterize how distributed scheduling, shared I/O datapaths, link asymmetry, and die-local caches affect compute--communication overlap on GPUs.

\noindent
{\bf LLM Serving and Communication Optimization.} Disaggregated serving systems~\cite{zhong2024distserve,patel2024splitwise,qin2025mooncake,nvidia2025nixl,amd2025mori} optimize KV-cache movement, while DeepSeek-V3~\cite{deepseek2024v3}, NanoFlow~\cite{zhu2025nanoflow}, and Flux~\cite{chang2025flux} overlap collectives with computation through pipelining and compute partitioning. ConCCL~\cite{agrawal2024conccl} and DMA-Latte~\cite{pati2025dmalatte} offload collectives to DMA engines. We show that these techniques can still incur substantial interference without accounting for physical scheduling domains, shared I/O resources, and chiplet boundaries. Our guidelines inform their design and integration on chiplet accelerators.

\section{Conclusion}
\label{sec:concl}

This paper systematically characterizes performance anomalies arising from concurrent computation and communication on chiplet GPUs. We identify four architectural root causes and derive three design guidelines centered on transport selection, execution coordination, and physical resource placement. Our vLLM-based prototype demonstrates substantial throughput and tail latency improvements across diverse LLM serving configurations. These findings highlight the importance of accounting for physical chiplet organization when designing software systems for emerging AI accelerators.

\clearpage
\bibliographystyle{plain}
\bibliography{bibs/reference}

\end{document}